\documentclass[pdflatex,sn-vancouver-num]{sn-jnl}
\usepackage{graphicx}
\usepackage{amsmath,amssymb,amsfonts}
\usepackage{booktabs}
\begin{document}
\title[Muscle-specific sEMG features in LBDD]{Muscle-specific analysis of surface electromyographic features in low bone density disorder: an exploratory mixed-effects study}
\author[1]{\fnm{Shahdab} \sur{Khan}}
\equalcont{These authors contributed equally to this work.}
\author*[2]{\fnm{Subhojit} \sur{Jash}}\email{subhojit.jash@iitg.ac.in}
\equalcont{These authors contributed equally to this work.}
\author[3]{\fnm{Akshay} \sur{Daydar}}
\author[2]{\fnm{Lipika} \sur{Boruah}}
\author[1]{\fnm{Saurabh} \sur{Kumar}}
\author[2,3]{\fnm{Subramani} \sur{Kanagaraj}}
\affil[1]{\orgdiv{Department of Medical Devices}, \orgname{National Institute of Pharmaceutical Education and Research (NIPER) Guwahati}, \orgaddress{\postcode{781101}, \state{Assam}, \country{India}}}
\affil*[2]{\orgdiv{Centre for Intelligent Cyber Physical Systems (CICPS)}, \orgname{Indian Institute of Technology (IIT) Guwahati}, \orgaddress{\postcode{781039}, \state{Assam}, \country{India}}}
\affil[3]{\orgdiv{Department of Mechanical Engineering}, \orgname{Indian Institute of Technology (IIT) Guwahati}, \orgaddress{\postcode{781039}, \state{Assam}, \country{India}}}

\abstract{Background: Low bone density disorder (LBDD) is 
primarily characterized by reduced bone density, but 
associated alterations in neuromuscular function may 
provide complementary information regarding functional 
status. Surface electromyography (sEMG) offers a non--invasive approach for characterizing muscle activity 
across multiple physiological domains. 

Objective: This study investigated whether sEMG 
characteristics differ between healthy individuals and 
individuals with LBDD and whether group-related differences 
are muscle-specific. 

Methods: Bilateral sEMG signals were recorded from the 
Biceps Femoris, Gastrocnemius Lateralis, Tibialis Anterior, 
and Vastus Lateralis in 30 participants, comprising 15 
healthy individuals and 15 participants with LBDD. Twenty--one features spanning time, frequency, and time-frequency 
domains were extracted. Initial group comparisons were 
performed using the Mann--Whitney U test. Linear mixed--effects models accounted for repeated measurements within 
participants and evaluated Group $\times$ Muscle effects 
while adjusting for body mass index (BMI). Estimated 
marginal means (EMMs) were subsequently calculated for each 
Group $\times$ Muscle combination, and 84 muscle-specific 
contrasts were evaluated using Holm correction. 

Results: Several nominal differences were identified in 
exploratory analyses. After EMM analysis and Holm 
correction, only frequency mean (FMN) at the Vastus 
Lateralis remained significant, with lower adjusted values 
in the LBDD group (226.63 vs. 240.86; difference = $-$14.23; 
95\% CI: $-$24.53 to $-$3.92; adjusted p = 0.027). 

Conclusion: FMN at the Vastus Lateralis represents a 
candidate sEMG feature associated with LBDD and warrants 
further investigation in larger, independently validated 
cohorts.}


\maketitle

\section{Introduction}\label{sec:introduction}

\begin{figure}[htbp]
\centering
\includegraphics[width=0.95\textwidth]{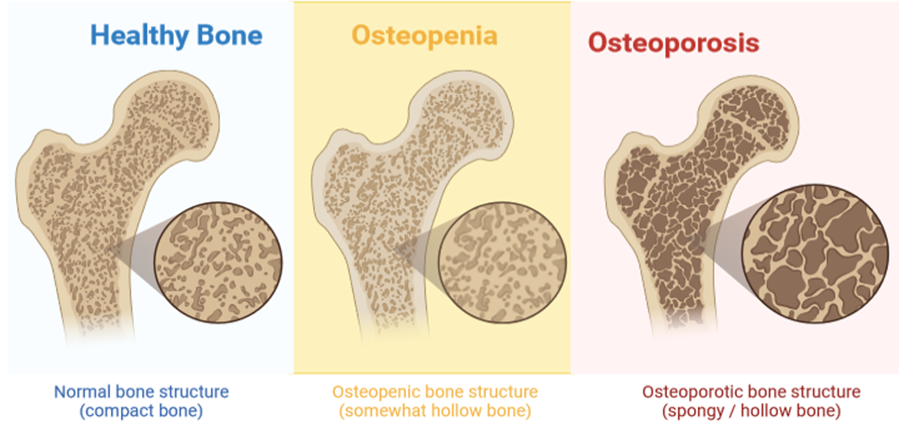}
\caption{Stages of Low Bone Density Disorders.}
\label{fig:1}
\end{figure}

Low bone density disorder (LBDD), encompassing conditions 
such as osteopenia and osteoporosis, is characterized by 
reduced bone mineral density (BMD) below the threshold of 
942 $\mathrm{mg\,cm^{-2}}$ that leads to an increased 
susceptibility to skeletal fragility and fractures 
\cite{ref1}. Although changes in bone density may remain 
clinically silent during the early stages, progressive 
deterioration can adversely affect physical function, 
mobility, and musculoskeletal performance \cite{ref2}. 
Osteopenia is generally considered an intermediate state of 
reduced bone density that may progress to osteoporosis when 
bone loss continues as indicated in Fig.~\ref{fig:1}. 
Consequently, assessment of bone health is important for 
identifying individuals at increased risk of further 
skeletal deterioration and fracture-related complications 
\cite{ref3}.  The relationship between bone health and 
physical function, extends beyond the properties of bone 
itself, as skeletal muscle plays an important role in 
mechanical loading, movement, and maintenance of 
musculoskeletal integrity  \cite{ref4}.

Bone and skeletal muscle form an interdependent functional 
system in which mechanical loading generated by muscle 
contraction contributes to bone adaptation \cite{ref2}. The 
mechanostat theory proposes that mechanical stimuli 
associated with muscle activity influence bone remodeling 
and maintenance of bone strength \cite{ref5}. Accordingly, 
alterations in muscle mass, strength, activation, and 
functional performance have been associated with reduced BMD 
in several populations \cite{ref6}. Previous studies have
reported associations between low muscle mass or muscle 
strength and osteopenia or osteoporosis, while other 
investigations have demonstrated relationships between 
skeletal muscle mass, gait characteristics, balance, and BMD 
\cite{ref7}. Interventions that improve muscle strength and 
mechanical loading have also been investigated for their 
potential effects on bone health. Collectively, these 
findings suggest that changes in bone density may be 
accompanied by measurable alterations in neuromuscular 
function.

Recent investigations have explored the identification of
muscles affected by LBDD through muscular parameters
\cite{ref8}. Lee et al. \cite{ref9} reported a significant 
decrease in Appendicular Skeletal Muscle Index (ASMI) in
subjects suffering from low bone density disorder, being a 
cause of higher fatigue and muscular dystrophy. Toshima et 
al. \cite{ref10} found that reduced BMD was associated with 
impaired gait, using bioelectrical impedance to analyze 
muscle function. Buyukavc et al. \cite{ref11} identified a 
walking speed of less than 0.8 m/sec over a 3-meter distance 
as a key indicator of this condition while also assessing 
muscle stability using a Biodex stability system with 
vibration incorporation. A study \cite{ref12} conducted on 
948 participants revealed a significant positive correlation 
between appendicular skeletal muscle mass index (ASMI) and 
lumbar bone mineral density (BMD) in adults. Ramos et al. 
\cite{ref13} studied the effect of a single low-frequency 
whole-body vibration (WBV) session on quadriceps muscle 
strength and balance in elderly individuals with osteopenia 
and osteoporosis. The study found a significant increase in 
muscle strength and balance within the WBV group after the 
session. A decrease in muscle activity for the hamstring, 
quadriceps and bicep femoris was reported to be the reason 
for the prognosis of the condition as reported by Holubiac 
et al. \cite{ref14}, and improvement was observed in the BMD 
of the subjects who followed high-impact exercise for lower 
limb muscles, as reported by Yu et al. \cite{ref8}.

Surface electromyography (sEMG) provides a non-invasive 
method for assessing the electrical activity of skeletal 
muscles through electrodes placed on the skin over the 
muscle of interest \cite{ref15}. sEMG signals contain 
information related to muscle activation and motor-unit 
recruitment and can be characterized using features from 
time, frequency, and time-frequency domains \cite{ref16}. 
Previous studies have used muscle strength, muscle mass, 
gait, balance, and other functional parameters to 
investigate the relationship between skeletal muscle and low 
bone density \cite{ref17}. However, these measures do not
directly characterize the temporal and spectral 
characteristics of muscle electrical activity. The ability 
of sEMG to simultaneously characterize multiple aspects of 
muscle activation therefore provides a potential approach 
for investigating neuromuscular characteristics associated 
with reduced bone density.

Despite the established relationship between skeletal muscle
characteristics and bone health, the muscle-specific sEMG 
characteristics associated with LBDD remain insufficiently 
characterized. In particular, lower-limb muscles have 
distinct anatomical locations and functional roles during 
locomotion, and therefore a group-related alteration in sEMG 
characteristics may not be expressed uniformly across 
muscles. Furthermore, bilateral recordings generate repeated 
observations within the same participant, requiring 
statistical approaches that account for within-subject 
dependence. Analyses based solely on independent group 
comparisons may not adequately address this structure or 
distinguish overall group effects from muscle-specific 
differences. A systematic evaluation of multiple sEMG 
features across different muscles, while accounting for 
repeated measurements and relevant covariates, may therefore 
provide a more informative assessment of neuromuscular 
differences associated with LBDD.

The present study investigated sEMG characteristics of four 
lower-limb muscles---Biceps Femoris, Gastrocnemius 
Lateralis, Tibialis Anterior, and Vastus Lateralis in 
healthy individuals and individuals with LBDD. Twenty-one 
features spanning time, frequency, and time-frequency 
domains were evaluated. Linear mixed-effects models were 
used to account for repeated measurements within 
participants and to examine the effects of participant 
group, muscle, and recording side while adjusting for body 
mass index where appropriate. Estimated marginal means were 
subsequently used to characterize muscle-specific 
differences between groups, with Holm correction applied to 
control for multiplicity across muscle-specific comparisons. 
The primary objective was to identify candidate sEMG 
features and muscles showing evidence of group-related 
differences, thereby providing an exploratory basis for 
future studies investigating the potential of sEMG as a non--invasive tool for characterizing neuromuscular alterations 
associated with low bone density.

\section{Materials and Methods}

\subsection{Study Design and Participants}

This study employed an exploratory cross-sectional design to 
investigate differences in surface electromyographic (sEMG) 
characteristics between healthy individuals and individuals 
with low bone density disorder (LBDD). More than 250 
individuals were initially screened for eligibility. 
Participants were adults between 20 and 70 years of age and 
included both males and females.

Participants were considered eligible when an appropriate 
assessment of bone status was available or when osteopenia 
or osteoporosis had been documented within the defined 
assessment period. Individuals with conditions that could 
substantially affect lower-limb neuromuscular function or 
interfere with sEMG assessment were excluded. The exclusion 
criteria included lower--limb injury, active fracture, 
multiple unexplained fractures, lower--limb implants, lower--limb amputation or prosthesis, epilepsy, muscle rigidity, 
and paralysis or previous stroke.

\begin{figure}[htbp]
\centering
\includegraphics[width=0.95\textwidth]{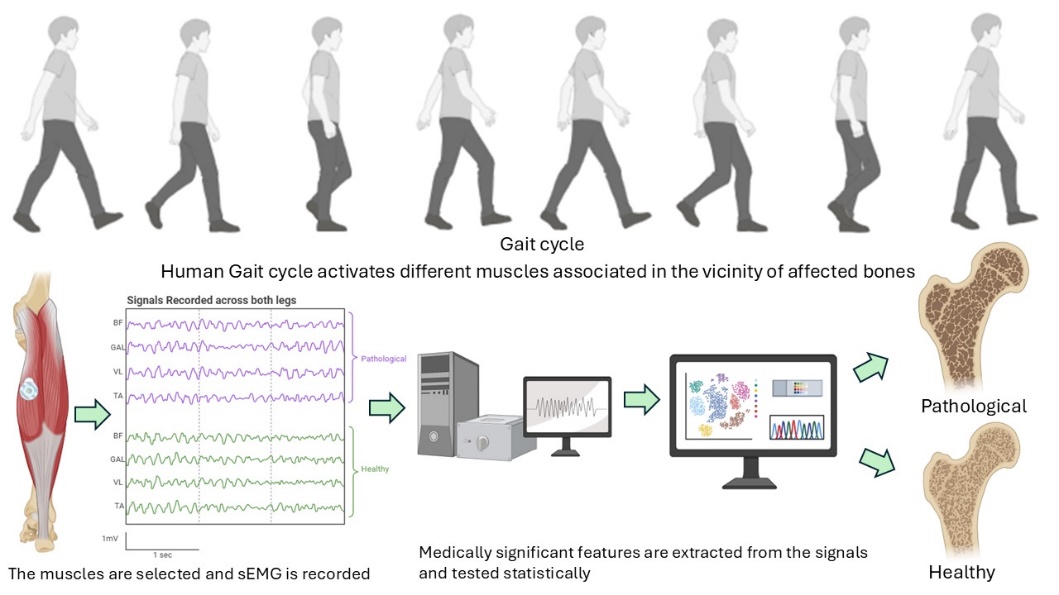}
\caption{The overall scheme of the study}\label{fig:2}
\end{figure}

Among the screened individuals, 49 participants were 
identified with osteopenia and 2 with osteoporosis. A final 
sample of 30 participants was selected for the sEMG study, 
comprising 15 healthy participants and 15 participants 
classified within the LBDD group. Bilateral sEMG recordings 
were obtained from four lower-limb muscles, resulting in 
measurements from eight muscle-side sites per participant.
Overall Scheme of the study is showed in Fig.~\ref{fig:2}.

Throughout the study, the researchers adhered to the 
necessary considerations and ethical guidelines and 
respected the privacy of the subjects. The study protocol 
was approved by the Institutional Human Ethics Committee 
(IHEC/SK/10/2020), and written informed consent was obtained 
from all participants before data collection.

\subsection{Assessment and Classification of Bone Status}

Bone status was assessed using the Sonost 2000 quantitative 
ultrasound system. Measurements were obtained at the 
calcaneal region, and the resulting T-score was used to 
characterize bone status. Participants in the healthy group 
had T-scores ranging from 3 to $-$1, whereas participants in 
the LBDD group had T-scores ranging from $-$1 to $-$2.5. The 
LBDD group therefore included participants within the 
osteopenic range and participants with low bone density 
according to the study classification criteria. The T-score 
was also retained as a continuous variable for subsequent 
correlation analyses to investigate associations between 
bone status and sEMG-derived features.

\begin{figure}[htbp]
\centering
\includegraphics[width=0.95\textwidth]{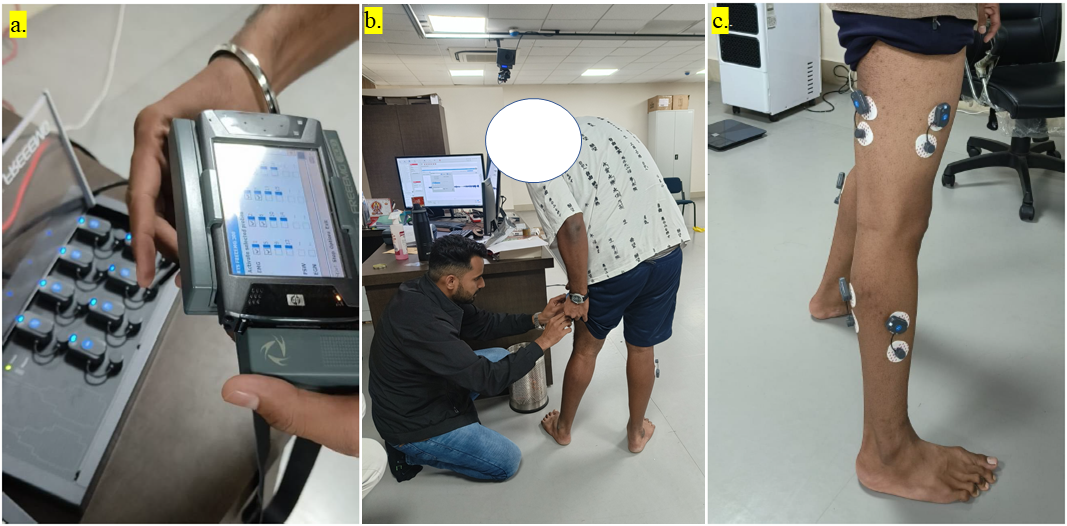}
\caption{Experiment prepration (a) Device (b) Subject (c) Electrodes at site}\label{fig:3}
\end{figure}

\subsection{sEMG Data Acquisition}

sEMG signals were recorded bilaterally from four lower-limb 
muscles: Biceps Femoris (BF), Gastrocnemius Lateralis (GAL), 
Tibialis Anterior (TA), and Vastus Lateralis (VL). Electrode 
placement was performed according to the recommendations of 
the Surface EMG for a Non-Invasive Assessment of Muscles 
(SENIAM) project \cite{ref18}. Disposable Ag/AgCl electrodes 
(3M, 4.5 $\times$ 4.2 cm) were used with an inter-electrode 
distance of 10 mm. sEMG signals were acquired using the BTS 
FREEMG system at a sampling frequency of 2 kHz. The 
preparation for sEMG data aquisition is showed in 
Fig.~\ref{fig:3}.

\begin{figure}[htbp]
\centering
\includegraphics[height=0.4\textheight]{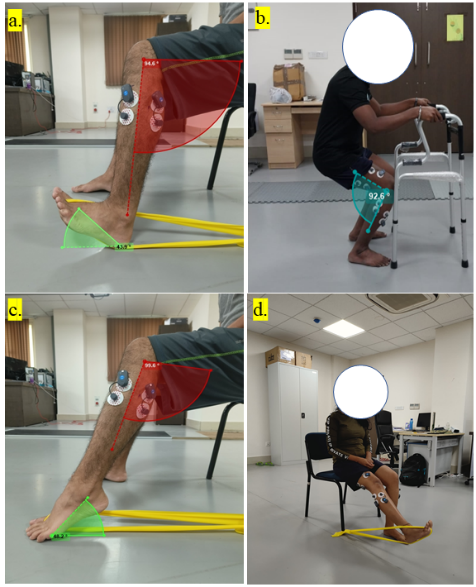}
\caption{Maximum voluntary contraction (a) Tibialis Anterior (b) Bicep Femoris (c) Gastrocnemius Lateralis (d) Vastus Lateralis}\label{fig:4}
\end{figure}

Prior to the walking task, muscle-specific maximum voluntary
contraction (MVC) recordings were obtained for normalization 
of the sEMG signals. MVC was elicited using muscle-specific 
resisted activities performed against TheraBand resistance. 
Resisted dorsiflexion was used to elicit MVC of the Tibialis 
Anterior, plantarflexion for the Gastrocnemius Lateralis, 
knee extension for the Vastus Lateralis, and resisted knee 
flexion for the Biceps Femoris. The lower-limb joints were 
maintained at approximately 90$^\circ$ $\pm$ 10$^\circ$ 
during the MVC procedures. The Subjects performing MVC is 
shown in Fig.~\ref{fig:4}.

Following MVC acquisition, participants performed a 10-m 
walking task at their normal self-selected walking speed. 
Three walking trials were recorded for each participant. The 
walking trials were processed independently during signal 
processing and feature extraction.

\subsection{sEMG Signal Preprocessing and MVC Normalization}

The acquired sEMG signals were processed using a fourth--order zero-phase Butterworth band-pass filter with cutoff 
frequencies of 20 and 450 Hz \cite{ref19}. The filtering 
procedure was applied to attenuate low-frequency motion--related artifacts and high-frequency noise while retaining 
the principal frequency content of the sEMG signals. The 
filtered signals were subsequently subjected to full-wave 
rectification \cite{ref20}.

MVC normalization was performed to reduce the influence of 
inter-individual differences in muscle activation amplitude. 
For each muscle, the walking sEMG recordings were normalized 
relative to the MVC obtained from the corresponding muscle--specific resisted contraction. Thus, normalization was 
performed separately for each muscle and was based on the 
MVC measurement acquired from that same muscle.

\subsection{EMG Feature Extraction}

A total of 21 sEMG features were extracted from the 
normalized signals. The features were selected to 
characterize the signals across time, frequency, and time-
frequency domains.

The time-domain features comprised mean absolute value
(MAV), mean absolute value slope (MAVS), integrated 
electromyography (IEMG), simple square integral (SSI), 
variance (VAR), standard deviation (STD), root mean square 
(RMS), waveform length (WL), zero crossings (ZC), zero--crossing rate (ZCR), slope sign changes (SSC), slope sign 
change rate (SSCR) \cite{ref21}.

The frequency-domain features comprised frequency mean 
(FMN), frequency median (FMD), modified median frequency  
(MMF), peak frequency (Peak\_Freq), and area under the power 
spectral density (Au\_PSD) \cite{ref22}.

Time-frequency characteristics of the sEMG signals were 
investigated using the continuous wavelet transform (CWT). 
The Symlet 7 (sym7) wavelet was selected as the mother 
wavelet, and the CWT was evaluated over scales 1-128. The 
wavelet transformation was used to characterize signal 
behaviour across multiple scales and to provide a time--frequency representation of the sEMG recordings. Wavelet--derived features were subsequently calculated from the 
transformed signal, including W\_Mean, W\_STD, W\_Energy, 
and W\_Entropy \cite{ref23,ref24}.

Feature extraction was performed from the complete 10-m 
walking recording for each trial. No sliding-window, 
overlapping-window, or segmented-window procedure was used. 
Consequently, each walking trial produced one value for each 
feature, muscle, and side.

The three walking trials were initially processed 
independently. For each participant, muscle, side, and 
feature, the corresponding values from the three trials were 
subsequently averaged to obtain a representative value. 
Therefore, the final statistical dataset contained one value 
per participant for each combination of feature, muscle, and 
side. Feature extraction was implemented using custom MATLAB 
routines.

\subsection{Statistical Analysis}

All statistical analyses were performed using Python version 
3.10.14.

\subsubsection{Group Comparisons}

Initial comparisons between the Healthy and LBDD groups were
performed using the Mann--Whitney U test. This non--parametric analysis was selected because the extracted sEMG 
features did not consistently follow a normal distribution. 
These comparisons were used to identify unadjusted 
differences in feature distributions between the two groups.

\subsubsection{Linear Mixed-Effects Models}

Because each participant contributed measurements from 
multiple muscles and both sides, observations within a 
participant were not considered statistically independent. 
Linear mixed-effects models (LMMs) were therefore used to 
account for within-participant correlation.

Two LMM specifications were evaluated for each sEMG feature.

The first model incorporated BMI as a continuous covariate:
\begin{equation} \mathrm{EMGFeature} \sim \mathrm{Group}\times\mathrm{Muscle} + \mathrm{BMI} + (1|\mathrm{Subject}) \end{equation}

The second model incorporated Side as a categorical fixed 
effect:
\begin{equation} \mathrm{EMGFeature} \sim \mathrm{Group}\times\mathrm{Muscle} + \mathrm{Side} + (1|\mathrm{Subject}) \end{equation}

Group and Muscle were specified as fixed effects, while
Subject was included as a random intercept. The Group 
$\times$ Muscle interaction was included to determine 
whether differences between the Healthy and LBDD groups 
varied according to muscle.

In the first model, BMI was included as a continuous 
covariate to account for potential variation associated with 
body composition. In the second model, Side was included as 
a categorical fixed effect to evaluate laterality-related 
variation in the extracted sEMG features.

For each model, fixed-effect coefficients, standard errors, 
95\% confidence intervals, and p-values were obtained. 
Statistical significance for individual model effects was 
initially evaluated at p $<$ 0.05.

\subsubsection{Estimated Marginal Means and Multiple--Comparison Correction}

To further characterize the Group $\times$ Muscle 
relationship identified by the mixed-effects models, 
estimated marginal means (EMMs) were calculated from the BMI--adjusted model for each Group $\times$ Muscle combination. 
EMMs were evaluated at the mean BMI of the study population. 
Pairwise comparisons between the Healthy and LBDD groups 
were then performed separately for each of the four muscles 
for each of the 21 sEMG features. This resulted in a total 
of 84 muscle-specific comparisons.

Because these comparisons involved multiple simultaneous
statistical tests, the Holm step-down procedure was applied 
across all 84 comparisons. The Holm-adjusted p-value was 
used for determining statistical significance, with an 
adjusted p$<$0.05 considered statistically 
significant. This analysis was used to identify the specific 
muscle-feature combinations for which the difference between 
the Healthy and LBDD groups remained statistically 
significant after correction for multiple comparisons.

\subsubsection{T-Score Correlation Analysis}

Spearman rank correlation analysis was performed to 
investigate the association between bone status, represented 
by the T-score, and the extracted sEMG features. Correlation 
analyses were conducted at the participant level. Thus, 
repeated muscle-side observations were not treated as 
independent participants. The analysis was used to explore 
monotonic associations between T-score and sEMG 
characteristics rather than to establish causal 
relationships.

\subsubsection{Regression Analysis}

Additional multivariable regression analyses were performed
separately for the three feature domains: time domain, 
frequency domain, and time-frequency domain. The coefficient 
of determination (R$^2$) was used to quantify the proportion 
of variability explained by each regression model. These 
regression analyses were used to assess the explanatory 
contribution of the extracted feature sets.

\subsection{Statistical Significance and Software}

For unadjusted statistical analyses, a two-sided p$<$0.05 
was considered statistically significant. For the 84 muscle-
specific EMM comparisons, statistical significance was 
determined using the Holm-adjusted p-values, with an 
adjusted p$<$0.05 considered significant.

Signal processing and feature extraction were performed 
using MATLAB, while statistical analyses and mixed-effects 
modeling were performed using Python version 3.10.14.

\section{Results}

\subsection{Participant Demographics}

\begin{figure}[htbp]
\centering
\includegraphics[width=0.95\textwidth]{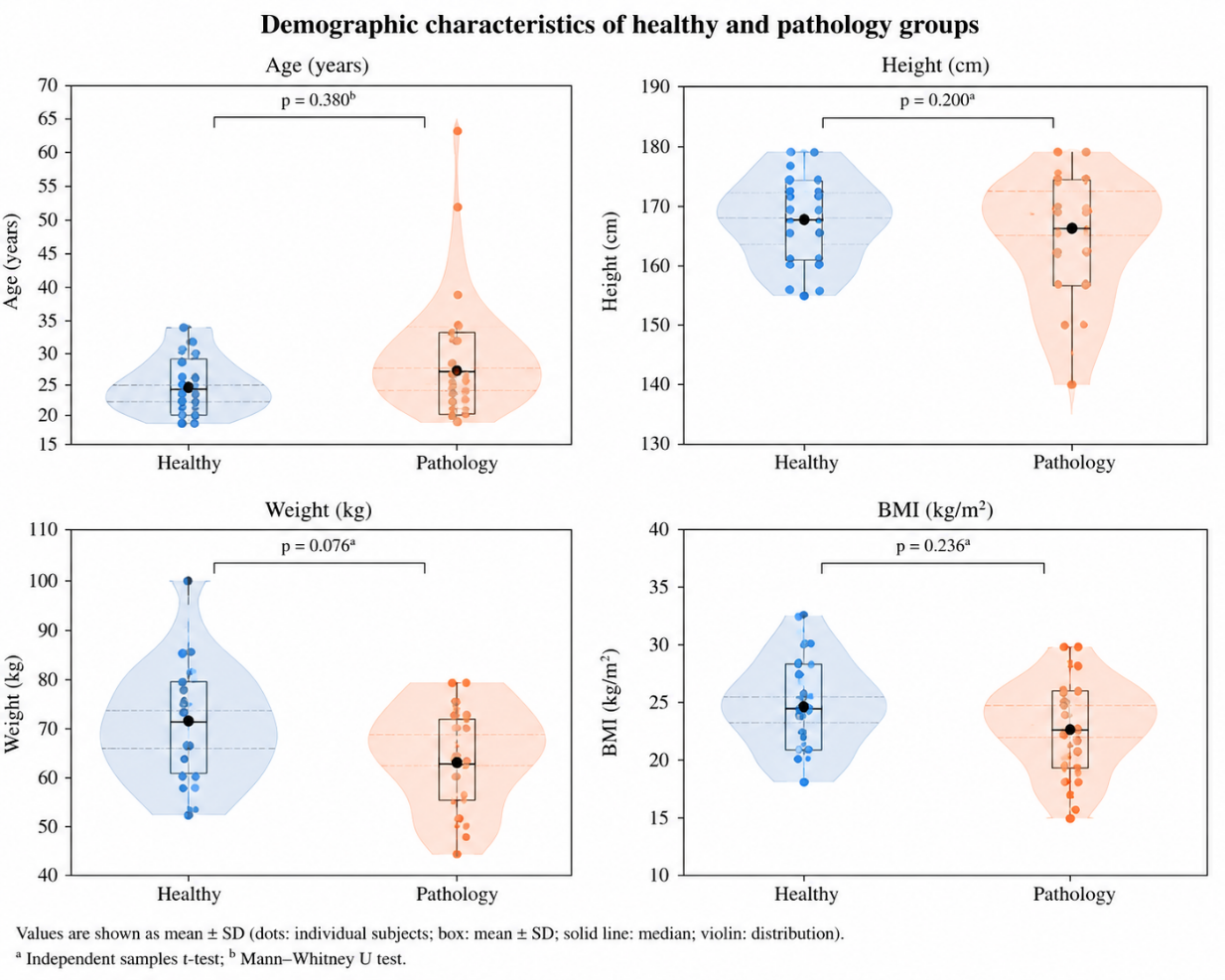}
\caption{Distribution of demographic and bone-status characteristics in the Healthy and LBDD groups.}\label{fig:5}
\end{figure}

A total of 30 participants were included in the final 
analysis, comprising 15 healthy participants and 15 
participants classified as having low bone density disorder 
(LBDD). The demographic characteristics of the two groups 
are illustrated in Fig.~\ref{fig:5}.

The healthy group had a mean age of 25.93 $\pm$ 3.47 years,
compared with 30.07 $\pm $ 11.77 years in the LBDD group. 
Mean height was 171.79 $\pm$ 6.79 cm in the healthy group 
and 167.55 $\pm$ 10.46 cm in the LBDD group, while mean body
weight was 72.44 $\pm$ 11.64 kg and 64.73 $\pm$ 11.28 kg, 
respectively. Mean BMI was 24.50 $\pm$ 3.24 kg/m$^2$ for the 
healthy group and 23.05 $\pm$ 3.32 kg/m$^2$ for the LBDD 
group.

No statistically significant between-group differences were 
observed for age (p = 0.380), height (p = 0.200), weight (p 
= 0.076), or BMI (p = 0.236). T-scores ranged from 3 to $-$1 
in the healthy group and from $-$1 to $-$2.5 in the LBDD 
group. These findings indicate that the two groups did not 
differ significantly in the measured baseline demographic 
characteristics.

\subsection{Group Comparisons}

Initial exploratory comparisons were performed using the 
Mann--Whitney U test to examine differences in sEMG feature 
distributions between the healthy and LBDD groups. The 
extracted features demonstrated non-normal distributions, 
and therefore the non-parametric analysis was used for the 
initial group-level comparisons.

\begin{figure}[htbp]
\centering
\includegraphics[width=0.95\textwidth]{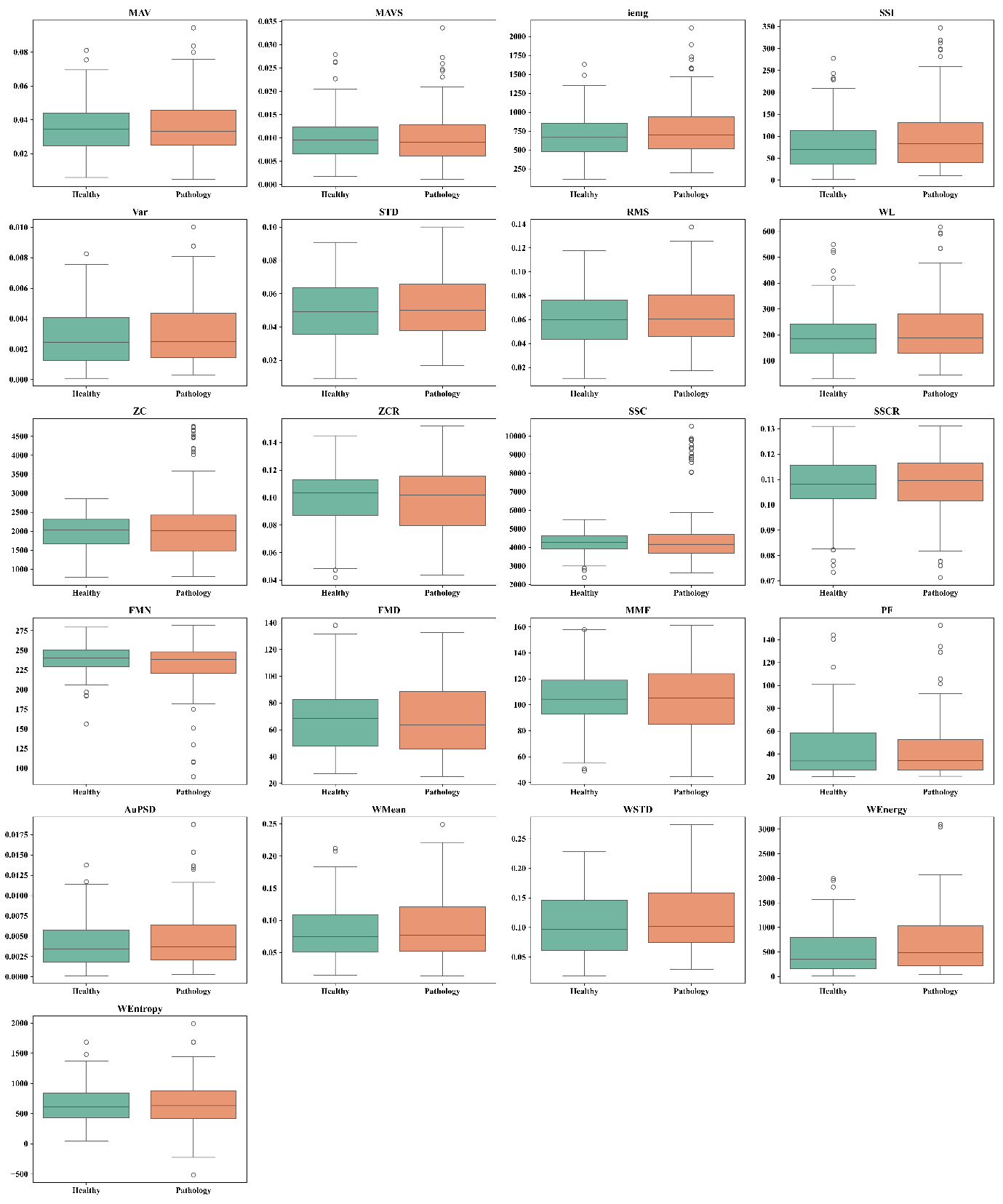}
\caption{Exploratory comparison of sEMG feature distributions between Healthy and LBDD groups. Box plots show the distributions of the extracted features across participants.}\label{fig:6}
\end{figure}

\begin{figure}[htbp]
\centering
\includegraphics[width=0.8\textwidth]{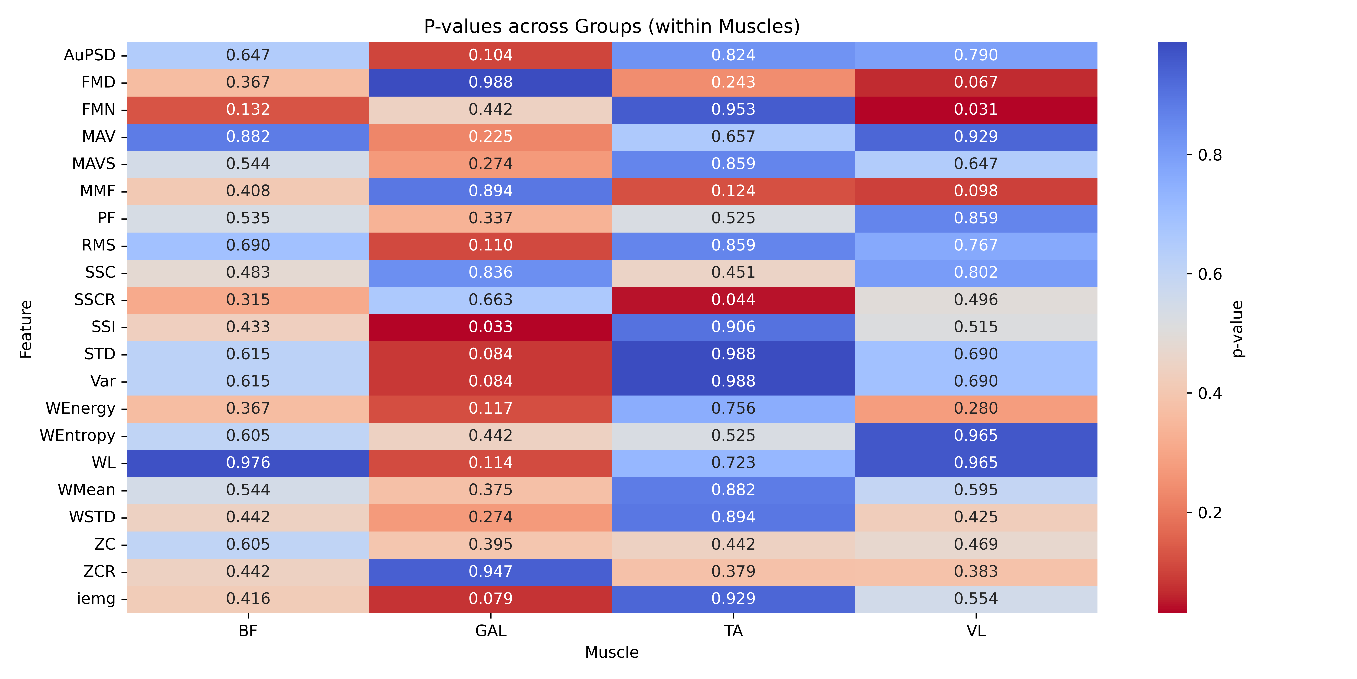}
\caption{Muscle-specific p-values from the exploratory group 
comparisons. The plot shows unadjusted p-values for the 21 
sEMG features across the four muscles. It depicts the 
distribution of p-values among the muscles for the two 
groups. The features SSI demonstrated a significant 
difference for GAL (p =0.033), SSCR was significantly 
different for TA (p = 0.044), and FMN showed a substantial 
difference for the VL (p = 0.030). In case of LBDD, there 
are more than ten features with significant differences in 
their feature values between the left and right 
leg}
\label{fig:7}
\end{figure}

Among the 21 extracted features, wavelet energy (W\_Energy)
showed a nominally significant difference between the groups 
(p = 0.043), with higher values observed in the LBDD group 
than in the healthy group. Muscle-specific exploratory 
comparisons identified additional nominal differences. 
Simple square integral (SSI) showed a difference at the 
Gastrocnemius Lateralis (GAL; p = 0.033), slope sign change 
rate (SSCR) showed a difference at the Tibialis Anterior 
(TA; p = 0.044), and frequency mean (FMN) showed a 
difference at the Vastus Lateralis (VL; p = 0.030). The 
distributions of the extracted features and the 
corresponding exploratory p-values are presented in Figures 
Fig.~\ref{fig:6}.and ~\ref{fig:7}, respectively.

The analysis identified Wavelet energy as the feature with 
statistically significant difference, with a p-value of 
0.043. The mean wavelet energy is higher in the case of 
pathological conditions compared to Healthy subjects. The 
study revealed that the characteristics of the muscles are 
substantially affected in patients with LBDD. Among the four 
muscles considered, three indicated one feature with a 
statistically significant difference between healthy and 
LBDD groups.

\begin{figure}[htbp]
\centering
\includegraphics[width=0.8\textwidth]{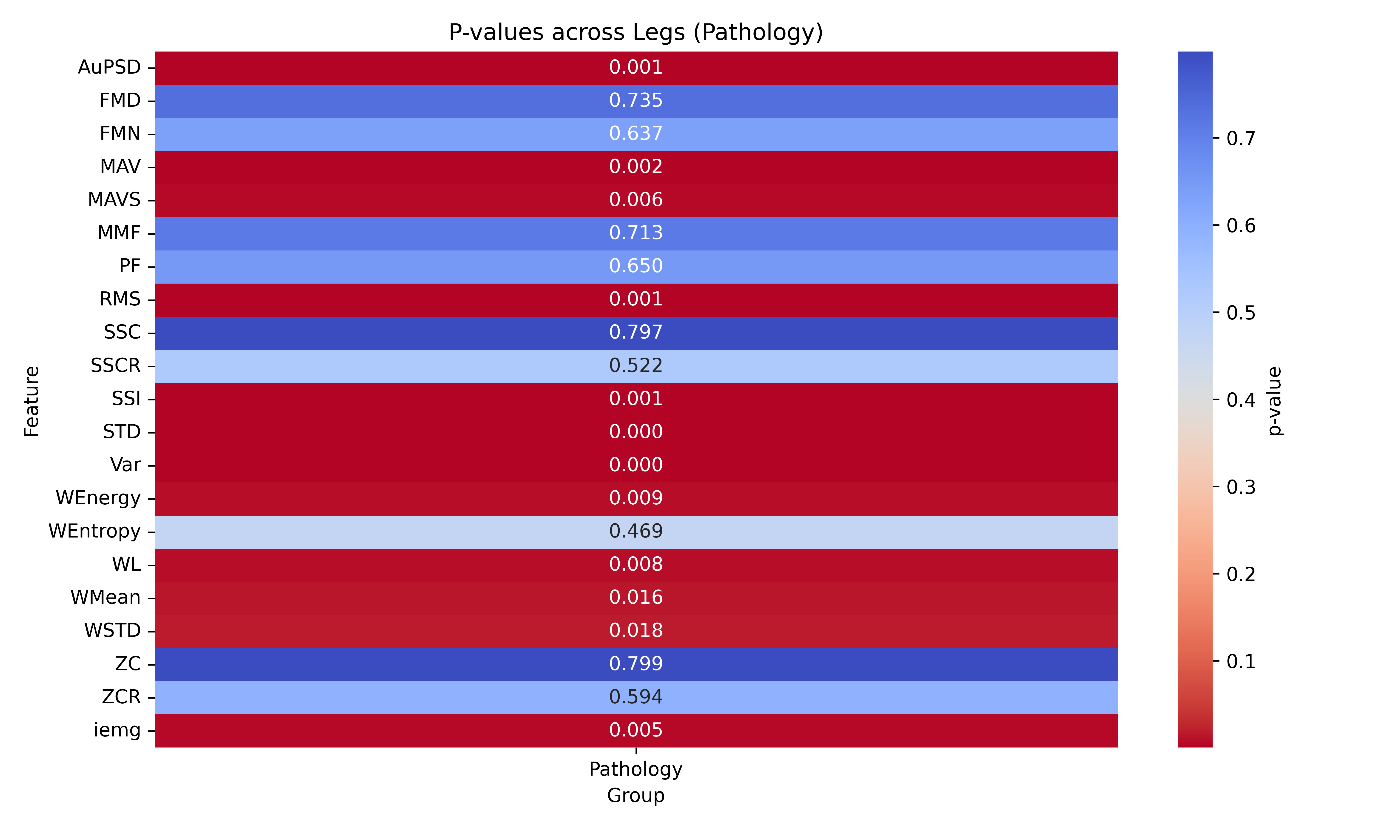}
\caption{Side--related effects identified using the side--adjusted linear mixed--effects models.}
\label{fig:8}
\end{figure}

The p-values of the features for the 
LBDD are shown in Fig~\ref{fig:8}, which highlights the 
lateral differences in the affected population. 

These findings were considered exploratory because the 
individual comparisons did not account for the repeated--measure structure of the data or the large number of muscle--specific comparisons. Consequently, the nominally 
significant findings were subsequently evaluated using 
linear mixed-effects models and estimated marginal mean 
comparisons with multiplicity correction.

\subsection{BMI-Adjusted Linear Mixed-Effects Analysis}

To account for repeated observations within participants
and to evaluate whether group-related differences varied 
according to muscle, BMI-adjusted linear mixed-effects 
models were fitted for each sEMG feature. The models 
included Group, Muscle, their interaction, and BMI as a 
covariate, with participant-specific random intercepts.

For most features, no significant main effect of 
participant group was identified. A significant group 
coefficient was observed for mean frequency (FMN), with 
the LBDD group showing a lower value than the healthy 
group at the reference muscle, Biceps Femoris ($\beta$ = 
$-$10.89, p = 0.0435). A significant Group $\times$ 
Muscle interaction was also observed for FMN at the 
Gastrocnemius Lateralis ($\beta$ = 10.28, p = 0.0359), 
indicating that the magnitude of the group-related 
difference in FMN varied according to muscle.

In addition to the group-related effects, several 
significant muscle effects were observed. Relative to 
Biceps Femoris, Gastrocnemius Lateralis and Tibialis 
Anterior demonstrated higher MAVS values, with 
coefficients of $\beta$ = 0.0041 (p $<$ 0.001) and $\beta$
= 0.0050 (p $<$ 0.001), respectively. Similar muscle--related differences were observed for waveform length 
(WL), zero crossing (ZC), zero crossing rate (ZCR), 
frequency median (FMD), modified median frequency (MMF), 
and peak frequency. Wavelet-domain features also 
demonstrated muscle-specific differences, with 
Gastrocnemius Lateralis and Tibialis Anterior showing 
lower W\_Mean, W\_STD, and W\_Energy values relative to 
Biceps Femoris. Overall, the BMI-adjusted mixed-effects 
analysis indicated that muscle type accounted for 
substantial variation in several sEMG features, while 
group-related effects were more limited and appeared to 
vary according to muscle.

\subsection{Side-Adjusted Linear Mixed-Effects Analysis}

A second linear mixed-effects model was fitted with 
recording side included as a covariate to evaluate 
potential bilateral differences while accounting for 
repeated measurements within participants.

Significant side-related effects were observed for several
sEMG features. Right-side recordings were associated with 
lower values than left-side recordings for MAV ($\beta$ = 
$-$0.0050, p = 0.0016), MAVS ($\beta$ = $-$0.0017, p = 
0.0007), IEMG ($\beta$ = $-$103.64, p = 0.0019), SSI 
($\beta$ = $-$23.32, p = 0.0009), variance (VAR; $\beta$ 
= $-$0.0007, p = 0.0005), standard deviation (STD; 
$\beta$ = $-$0.0073, p = 0.0002), RMS ($\beta$ = 
$-$0.0089, p = 0.0003), waveform length (WL; $\beta$ = 
$-$34.92, p = 0.0008), and area under the power spectral 
density (Au\_PSD; $\beta$ = $-$0.0011, p = 0.0007). 
Additional side-related effects were observed for W\_Mean 
($\beta$ = $-$0.0093, p = 0.0386) and W\_STD ($\beta$ = 
$-$0.0115, p = 0.0364).

These findings demonstrate the presence of systematic 
bilateral variation in several sEMG characteristics. The 
LMM findings demonstrated that muscle type exerted a 
greater influence on EMG characteristics than participant 
group, while adjustment for recording side revealed 
additional bilateral differences across several EMG 
features.

\subsection{Estimated Marginal Means and Holm-Corrected 
Muscle-Specific Comparisons}

To determine whether the group-related effects identified 
by the mixed-effects models corresponded to specific 
muscle-level differences, estimated marginal means (EMMs) 
were calculated from the BMI-adjusted models at the mean 
BMI. Pairwise comparisons between the healthy and LBDD 
groups were performed separately for each of the 21 
features across the four muscles, resulting in 84 muscle--specific comparisons. The resulting p-values were 
adjusted using the Holm step-down procedure across all 84 
comparisons.

\begin{figure}[htbp]
\centering
\includegraphics[width=0.95\textwidth]{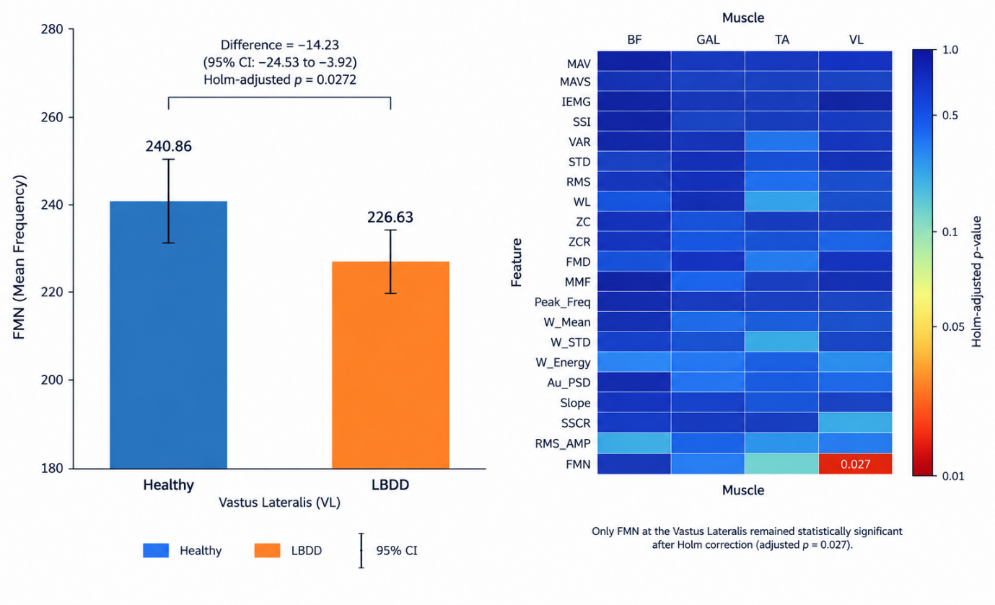}
\caption{a. Estimated Marginal Means of frequency mean (FMN) at the Vastus Lateralis for healthy and LBDD groups. b. Heatmap of Holm-adjusted p-values for the 84 muscle-specific estimated marginal mean comparisons.}
\label{fig:9}
\end{figure}

After multiplicity correction, only one muscle-feature 
combination remained statistically significant: FMN at the
Vastus Lateralis. The estimated marginal mean of FMN was 
240.86 in the healthy group and 226.63 in the LBDD group. 
The estimated difference between the LBDD and healthy 
groups was $-$14.23, with a 95\% confidence interval of 
$-$24.53 to $-$3.92. The unadjusted p-value was 0.0068 
and remained statistically significant after Holm 
correction (adjusted p = 0.0272). The corresponding EMM 
comparison is illustrated in Fig~\ref{fig:9}.a. The 
result indicates that the lower FMN observed in the LBDD 
group was specifically evident at the Vastus Lateralis 
after adjustment for BMI and correction for the 84 muscle-
specific comparisons.

A second nominal comparison was observed for FMN at the
Biceps Femoris, where the estimated marginal means were 
251.49 for the healthy group and 240.86 for the LBDD 
group. The estimated difference was $-$10.63, with an 
unadjusted p-value of 0.0432. However, this comparison 
did not remain significant after Holm correction 
(adjusted p = 0.1297). The remaining 82 muscle-feature 
comparisons also did not reach statistical significance 
after Holm adjustment. Thus, although several nominal 
differences were identified in the initial exploratory 
analyses and mixed-effects models, the EMM analysis with 
multiplicity correction identified FMN at the Vastus 
Lateralis as the only robust muscle-specific group 
difference. The complete pattern of Holm-adjusted p--values across the 84 muscle-specific comparisons is 
summarized in Fig~\ref{fig:9}.b.

\subsection{Association Between T-Score and sEMG Features}

\begin{figure}[htbp]
\centering
\includegraphics[width=0.95\textwidth]{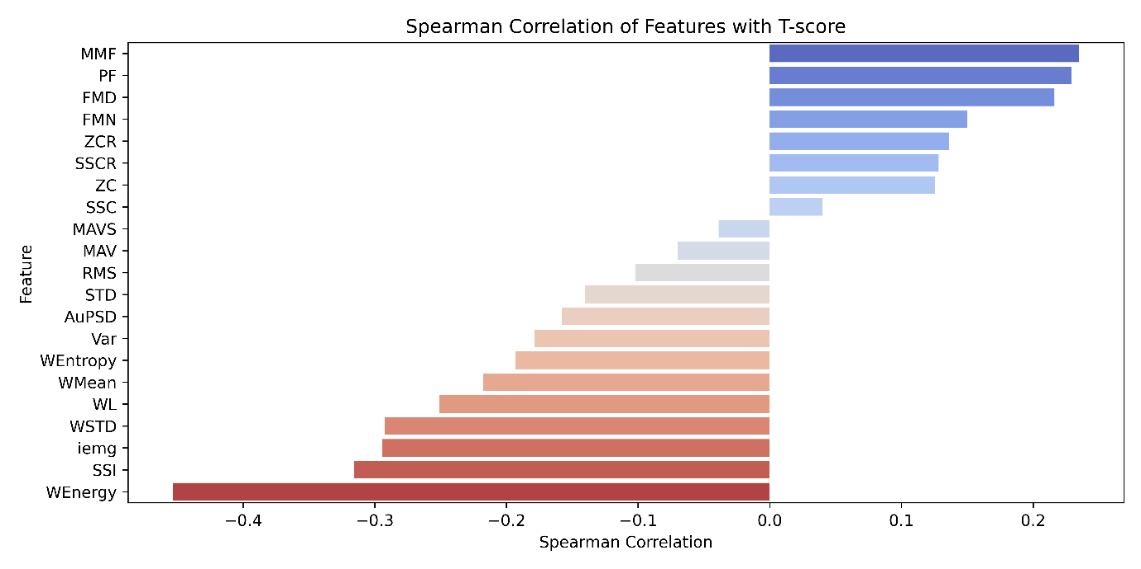}
\caption{Spearman correlations between participant-level 
T-scores and sEMG features. Correlation coefficients are 
shown for the extracted features, with W\_Energy
demonstrating the strongest negative association and MMF 
the strongest positive association}\label{fig:10}
\end{figure}

Spearman correlation analysis was performed at the 
participant level to examine the association between bone--status T-scores and the extracted sEMG features. Among 
the evaluated features, W\_Energy demonstrated the 
strongest negative association with T-score, whereas MMF 
showed the strongest positive association. The 
correlation coefficients for the extracted features are 
summarized in Fig~\ref{fig:10}.

These correlations provide exploratory evidence of an 
association between bone-status measurements and selected 
sEMG characteristics.

\subsection{Regression Analysis}

\begin{figure}[htbp]
\centering
\includegraphics[width=0.95\textwidth]{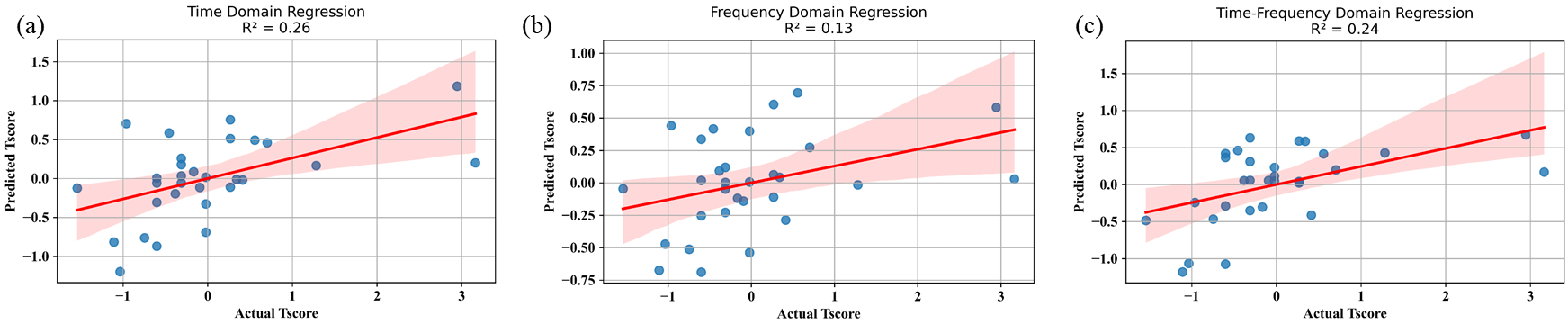}
\caption{Regression analysis across (a) time domain (b) 
frequency domain (c) time-frequency 
domain.}\label{fig:11}
\end{figure}

Multivariable regression analyses were performed
separately for the time-domain, frequency-domain, and 
time-frequency-domain feature sets to examine their 
relationship with participant-level T-scores. The 
coefficient of determination (R$^2$) was 0.263 for the 
time-domain features, 0.130 for the frequency-domain 
features, and 0.244 for the time-frequency-domain 
features, as depicted in Fig~\ref{fig:11}.

Among the three feature domains, the time-domain model 
yielded the highest R$^2$ (0.263), followed by the time-
frequency-domain model (R$^2$ = 0.244) and the frequency-
domain model (R$^2$ = 0.130). These values indicate that 
the feature domains explained a limited-to-moderate 
proportion of the observed variation in T-score within 
this sample.

\section{Discussion}

\subsection{Principal findings}

The study investigated whether surface electromyographic 
(sEMG) characteristics differ between healthy individuals 
and individuals with low bone density disorder (LBDD), 
and whether these differences are dependent on the muscle 
examined. Bilateral sEMG recordings were obtained from 
four lower-limb muscles during walking, and 21 features 
spanning time, frequency, and time-frequency domains were 
evaluated. Because each participant contributed repeated 
measurements across muscles and sides, linear mixed--effects models (LMMs) were used to account for within-
subject dependence. Estimated marginal means (EMMs) were 
subsequently used to obtain muscle-specific group 
comparisons, with Holm correction applied across the 84 
resulting contrasts.

The principal finding was a lower frequency mean (FMN) at 
the Vastus Lateralis (VL) in the LBDD group. The BMI--adjusted EMM was 226.63 in the LBDD group compared with 
240.86 in the healthy group, corresponding to a 
difference of $-$14.23 (95\% CI: $-$24.53 to $-$3.92; 
Holm-adjusted p = 0.027). Importantly, this was the only 
one of the 84 muscle-specific comparisons that remained 
statistically significant following multiplicity 
correction. Thus, the most robust finding of the present 
study is not a generalized reduction in sEMG activity 
across LBDD, but rather a muscle-specific difference in a 
frequency-domain characteristic at the VL.

The lower FMN observed at the VL represents the principal 
muscle-specific finding of this study. FMN describes the 
frequency distribution of the sEMG signal and is 
influenced by the characteristics of motor-unit action 
potentials and their recruitment during muscle activity. 
A reduction in FMN may therefore reflect changes in the 
spectral composition of muscle activation. One possible explanation is that alterations in muscle 
recruitment strategy, neuromuscular activation, fatigue 
characteristics, or muscle composition may contribute to 
the observed spectral difference. Changes in the relative 
contribution of faster and slower-contracting muscle 
fibers have also been associated with alterations in sEMG 
frequency characteristics. The VL has an important role in knee extension and 
contributes substantially to lower-limb function during 
walking. This reduction is consistent with physiological 
changes associated with chronic osteopenia, which cause 
VL atrophy, a decrease in oxidative capacity and a fibre 
type shift from fast-twitch (type II) to slow-twitch 
(type I) muscle fibres. These changes collectively lead 
to a decrease in the overall frequency mean \cite{ref25}. Consequently, a difference in its frequency--domain characteristics may be relevant to locomotor 
function in individuals with reduced bone status 
\cite{ref25}. Nevertheless, the present findings 
establish an association between LBDD status and VL FMN 
rather than a causal relationship.

Several additional differences were identified during the
exploratory analyses, including higher overall wavelet 
energy in the LBDD group and nominal muscle-specific 
differences in simple square integral (SSI) at the 
Gastrocnemius Lateralis (GAL). This increase in energy 
suggests a large number of muscle fibres are involved 
during the task, potentially as a compensatory mechanism 
in response to muscle weakness associated with LBDD 
\cite{ref26,ref27}. It also reflects an adaptive 
neuromuscular strategy to maintain functional performance 
despite compromised musculoskeletal integrity 
\cite{ref28}, slope sign change rate (SSCR) at the 
Tibialis Anterior (TA), and FMN at the VL. These 
findings provide potentially useful physiological 
hypotheses; however, none of the W\_Energy, SSI-GAL, or 
SSCR-TA comparisons remained statistically significant 
after the Holm correction.

\subsection{LMM findings: Muscle-specific effects,  importance of the Group $\times$ Muscle interaction, Laterality and bilateral differences}

The LMM analysis demonstrated that muscle identity 
contributed substantially to variability in several sEMG 
features. Significant muscle-related differences relative 
to the Biceps Femoris reference were observed for 
features including MAVS, WL, ZC, ZCR, FMD, MMF, Peak 
Frequency, W\_Mean, W\_STD, and W\_Energy.

The BMI-adjusted LMM also identified a significant Group 
$\times$ Muscle interaction for FMN involving the GAL. 
This interaction indicates that the relationship between 
participant group and FMN was not uniform across the 
examined muscles. Such muscle-dependent behavior may 
reflect differences in anatomical structure, functional 
role, recruitment strategy, or compensatory neuromuscular 
responses during walking \cite{ref29}. The EMM analysis 
provides an important refinement of this interpretation 
by showing that, after evaluating the individual muscle-
specific contrasts and correcting for multiple 
comparisons, the robust group difference was localized to 
the VL.

The side-adjusted LMM identified significant right--versus--left differences in several features, including MAV, 
MAVS, IEMG, SSI, VAR, STD, RMS, WL, Au\_PSD, W\_Mean, and 
W\_STD. These findings demonstrate that recording side 
represents an important source of variability in lower--limb sEMG measurements \cite{ref30}.

The study proposed that reduced bone status might 
contribute to asymmetric movement or loading strategies, 
potentially causing one limb to bear a different 
mechanical demand from the other. A future study 
specifically testing the Group $\times$ Side interaction, 
preferably together with gait and force-plate 
measurements, would be better suited to determine whether 
LBDD is associated with disease-specific bilateral 
asymmetry.

\subsection{Other exploratory findings and 
possible compensatory activation}

Wavelet energy showed a nominal difference between the 
Healthy and LBDD groups in the initial Mann--Whitney 
analysis (p = 0.043), with higher values observed in the 
LBDD group. Wavelet-domain features characterize signal 
energy across time-frequency components and may capture 
changes in the distribution and intensity of muscle 
activation during walking. One possible interpretation of the higher W\_Energy is altered or compensatory muscle recruitment. Individuals experiencing changes in musculoskeletal function may modify their activation strategy to maintain locomotor performance \cite{ref31}. Increased recruitment or altered coordination could theoretically result in increased signal energy during walking \cite{ref32}.

The nominal difference in SSI at the GAL provides another 
potentially informative observation. The GAL contributes 
to plantarflexion and propulsion during walking, and SSI 
reflects the cumulative magnitude of the sEMG signal over 
the analyzed recording. A change in SSI may therefore 
indicate altered activation demands or recruitment during 
locomotion \cite{ref33}. In the present study, SSI at the 
GAL differed between groups in the exploratory analysis 
(p = 0.033). This could be compatible with an altered 
activation strategy or increased activation demand during 
walking in individuals with LBDD. Similarly, SSCR at the TA showed a nominal group difference (p = 0.044). SSCR is sensitive to rapid changes in the sEMG waveform and is related to the temporal characteristics of motor-unit activation. Changes in SSCR may therefore reflect differences in activation dynamics and may be influenced by factors such as fatigue or changes in neuromuscular control. The original interpretation also considered possible changes in tendon or muscle properties as potential contributors to altered activation dynamics \cite{ref23}.

Nevertheless, neither SSI--GAL nor SSCR--TA remained 
significant following Holm correction. These observations 
should consequently be treated as hypothesis--generating 
rather than clinical markers.

\subsection{Relationship between sEMG features and T-
score}

The participant-level Spearman analysis provided 
additional information regarding the relationship between 
sEMG characteristics and bone-status measurements. 
W\_Energy showed the strongest negative correlation with 
T-score, whereas MMF showed the strongest positive 
correlation. These associations suggest that certain 
characteristics of neuromuscular activity may vary with 
the continuous measure of bone status.

The direction of these associations is nevertheless 
biologically interesting because muscle activity and 
skeletal loading are interconnected \cite{ref34}. Muscle contraction 
contributes to mechanical loading of bone, while 
alterations in musculoskeletal structure or function may 
influence movement and muscle recruitment \cite{ref35}. Longitudinal 
studies will be necessary to determine whether changes in 
sEMG characteristics track changes in bone status over 
time.

\subsection{Feature-domain regression analysis}

The multivariable regression analysis further explored 
the contribution of different feature domains to T-score. 
The time-domain model produced the highest R$^2$ (0.263), 
followed by the time-frequency-domain model (0.244) and 
frequency-domain model (0.130)

However, the regression models should be regarded as 
exploratory. An R$^2$ of 0.263, for example, does not 
establish a clinically useful predictive model, and the 
analysis was performed in a relatively small cohort 
without independent validation. Larger studies should 
determine whether combinations of sEMG features, 
demographic variables, muscle strength, body composition, 
and direct bone-density measures can improve explanatory 
and predictive performance.

\subsection{Muscle--bone interaction and potential 
clinical relevance}

The study identifies an association between LBDD status 
and specific characteristics of neuromuscular activity, 
with FMN at the VL emerging as the most robust muscle-
specific finding. Whether this feature can contribute to 
screening, classification, or clinical decision-making 
requires prospective validation.

The exploratory findings involving activation magnitude, 
spectral characteristics, and muscle-specific responses 
also provide a rationale for investigating how 
neuromuscular function changes with exercise or 
rehabilitation. Resistance and weight-bearing exercise 
have been studied in the context of improving muscle 
strength and supporting skeletal health. The present 
study did not evaluate an exercise intervention and 
therefore cannot determine whether exercise modifies the 
identified sEMG characteristics or bone status.

Future interventional studies could investigate whether 
changes in sEMG features occur alongside changes in 
muscle strength, gait performance, muscle mass, and bone-
density measurements. Such studies may help clarify 
whether the observed sEMG patterns represent consequences 
of reduced bone status, compensatory adaptations, or 
modifiable neuromuscular characteristics.

\section{Conclusion}

This study investigated surface electromyographic 
characteristics associated with low bone density disorder 
(LBDD) using 21 features derived from bilateral 
recordings of the Biceps Femoris, Gastrocnemius 
Lateralis, Tibialis Anterior, and Vastus Lateralis during 
a standardized 10-m walking task. The findings 
demonstrate that sEMG characteristics are strongly 
influenced by the anatomical muscle and recording side, 
emphasizing the importance of accounting for muscle--specific and repeated-measure effects when investigating 
neuromuscular differences associated with LBDD.

Among the evaluated features, frequency mean (FMN) at the 
Vastus Lateralis showed the most consistent group-related 
difference. After adjustment for BMI, estimation of 
marginal means, and Holm correction across 84 muscle-
specific comparisons, FMN remained significantly lower in 
the LBDD group than in the healthy group (226.63 vs. 
240.86; difference = $-$14.23; 95\% CI: $-$24.53 to 
$-$3.92; adjusted p = 0.027). This finding suggests that 
alterations in the frequency characteristics of Vastus 
Lateralis activity may be associated with LBDD. However, 
the underlying physiological mechanism cannot be 
established from the present cross-sectional data and may 
involve differences in motor-unit recruitment, muscle 
activation strategy, muscle composition, or functional 
adaptation.

Several additional findings, including higher wavelet 
energy in the LBDD group and nominal muscle-specific 
differences in SSI and SSCR, provide potentially relevant 
physiological observations. Similarly, the observed 
associations between selected sEMG features and T-score 
support the possibility of a relationship between 
neuromuscular electrical activity and bone status. 
Nevertheless, these findings did not remain significant 
following correction for multiple muscle-specific 
comparisons and should therefore be considered 
exploratory rather than definitive evidence of disease-
related alterations.

The study also demonstrated substantial effects of muscle 
and laterality on sEMG characteristics. These findings 
indicate that direct comparison of pooled sEMG 
measurements without accounting for anatomical muscle and 
side may obscure or exaggerate group-related differences. 
The use of muscle-specific MVC normalization, repeated 
walking trials, linear mixed-effects modelling, estimated 
marginal means, and multiplicity correction provides a 
structured approach for addressing these sources of 
variability.

The findings should be interpreted in light of several 
limitations. The sample size was relatively small (n = 
30), the study was cross-sectional, and bone status was 
characterized using quantitative ultrasound rather than 
dual-energy X-ray absorptiometry (DXA). Potentially 
important factors such as age, sex, physical activity, 
muscle strength, muscle mass, gait characteristics, and 
other neuromuscular or metabolic variables were not 
comprehensively incorporated into the models. In 
addition, the study did not include an independent 
validation cohort or diagnostic-performance analyses such 
as receiver operating characteristic analysis, 
sensitivity, specificity, or external validation. 
Therefore, FMN at the Vastus Lateralis should be regarded 
as a candidate feature associated with LBDD rather than a 
validated diagnostic biomarker.

Overall, the results provide exploratory evidence that 
sEMG may capture muscle-specific neuromuscular 
characteristics associated with low bone density, with 
FMN at the Vastus Lateralis emerging as the most robust 
finding after correction for multiple comparisons. 
Larger, longitudinal and independently validated studies 
incorporating DXA-based bone measurements, muscle 
strength and mass, physical activity, gait 
characteristics, and relevant demographic and clinical 
covariates are required to determine whether this 
association is reproducible and whether sEMG-derived 
features can ultimately contribute to non-invasive 
assessment of bone health.

\backmatter
\section{Data and code availability statement}
The original contributions presented in the study are 
included in the article/supplementary material, further
inquiries can be directed to the corresponding authors.

\section{Ethics Statement}
The studies involving humans were approved by 
Institutional Human Ethics Committee 
(IHEC/SK/10/2020).The studies were
conducted in accordance with the local legislation and 
institutional requirements. The participants provided 
their written informed consent to participate in this 
study.

\section{Acknowledgements}
The researchers of this study would like to extend 
our sincere appreciation for the generous support 
provided by Centre for Intelligent Cyber Physical 
Systems (CICPS) Indian Institute of Technology (IIT) 
Guwahati, Department of Mechanical Engineering, Indian 
Institute of Technology (IIT) Guwahati, Department of 
Medical Devices National Institute of Pharmaceutical 
Education and Research (NIPER) Guwahati.  Additionally, 
we would like to express our gratitude to all the 
participants who willingly took part in
this research.

\section{Conflict of Interest}
The authors declare that the research was conducted in 
the absence of any commercial or financial 
relationships that could be construed as a potential 
conflict of interest.

\end{document}